\documentclass[aps,prl,reprint,superscriptaddress,nofootinbib,floatfix]{revtex4-2}

\usepackage{amsmath,amssymb}
\usepackage{graphicx}
\usepackage[colorlinks=true,citecolor=blue,urlcolor=blue,linkcolor=blue]{hyperref}

\begin{document}

\title{Geometric Berezinskii-Kosterlitz-Thouless Transition in Two-Sided Level Set Percolation of the Discrete Gaussian Free Field}
\author{Shuo Wei}\affiliation{ Department of Modern Physics, University of Science and Technology of China, Hefei 230026, China} 
\author{Pierre Nolin}\email{nolin@hku.hk}\affiliation{Department of Mathematics, University of Hong Kong, Pokfulam, Hong Kong, China}
\author{Wei Qian}\email{weiqian0@hku.hk}\affiliation{Department of Mathematics, University of Hong Kong, Pokfulam, Hong Kong, China}
\author{Youjin Deng} \email{yjdeng@ustc.edu.cn} \affiliation{ Department of Modern Physics, University of Science and Technology of China, Hefei 230026, China} \affiliation{Hefei National Laboratory, University of Science and Technology of China, Hefei 230088, China} \affiliation{Hefei National Research Center for Physical Sciences at the Microscale and School of Physical Sciences, University of Science and Technology of China, Hefei 230026, China}
\date{\today}

\begin{abstract}
We report a Berezinskii--Kosterlitz--Thouless (BKT) transition in
two-sided level-set percolation of the two-dimensional discrete
Gaussian free field, arising from geometric connectivity rather than
thermal unbinding of vortex pairs. Large-scale Monte Carlo simulations
show that the connectivity changes at \(h_c=1.536(5)\) from a
short-range phase to an extended critical phase, addressing the open
mathematical question of a finite-height transition. On the
short-range side, the connectivity length exhibits an essential BKT
singularity, \(\xi\sim e^{b/\sqrt{h_c-h}}\). For \(h\ge h_c\),
criticality persists: the connectivity exponent \(\eta\) starts at
\(1/4\) at \(h_c\), decreases continuously, and approaches
\(\eta\propto1/h^2\) at large \(h\). The wrapping probability
satisfies \(0<R<1\) at every finite \(h\ge h_c\) and tends to \(1\) only as
\(h\to\infty\), and the large-\(h\) tail matches rigorous crossing bounds
at heights \(\sim\sqrt{\ln\ln L}\). These results establish a purely
geometric BKT transition in a system without thermal vortex excitations.
\end{abstract}

\maketitle

Percolation is one of the most successful paradigms in statistical physics and
probability theory, with broad applications across the sciences, engineering, and
industry \cite{stauffer_aharony_1992,grimmett_1999,xiang_et_al_2025,almeida_2023}. In its standard lattice form, sites or bonds are
occupied independently, and the system undergoes a continuous transition
characterized by an order parameter---the probability that a site belongs to the
spanning cluster. 
The continuous nature of this transition is remarkably robust:
simple modifications, such as changing the lattice geometry, only shift the
critical point \cite{araujo_et_al_2014,jacobsen_2014}, whereas new universality classes can emerge when the percolation
rules are altered substantially, as in rigidity percolation
\cite{jacobs_thorpe_1996,javerzat_2024} or in Achlioptas-type processes
\cite{achlioptas_dsouza_spencer_2009,ziff_2009,da_costa_2010,riordan_warnke_2011,li_wang_deng_2023}.

A qualitatively different continuous transition is the Berezinskii--Kosterlitz--Thouless (BKT) transition, 
which lies beyond the Landau paradigm.
In the two-dimensional (2D) XY model, the Mermin--Wagner
theorem forbids spontaneous breaking of the continuous symmetry
at nonzero temperature \cite{mermin_wagner_1966}.
However, the system undergoes a BKT transition at $T_{\rm BKT}$ driven by the unbinding of vortex--antivortex pairs
\cite{berezinskii_1971,kt_1973,kosterlitz_1974}. Below $T_{\rm BKT}$, the spin-spin
correlation function decays algebraically with distance, with a temperature-dependent exponent. 
BKT physics has been extensively studied experimentally in superfluids and
superconductors, Josephson-junction arrays, and ultracold atomic gases
\cite{bishop_reppy_1978,hebard_fiory_1980,resnick_1981,hadzibabic_2006}. BKT-like percolation transitions have also been reported for
clusters defined on low-temperature XY spin configurations, containing thermal vortex excitations~\cite{hu_deng_blote_2011}.

Here we report strong numerical evidence for a purely geometric BKT-type
transition in two-sided level-set percolation of the 2D discrete
Gaussian free field (DGFF), whose Hamiltonian contains only spin-wave
fluctuations and no thermal vortices. For a height threshold \(h\), the occupied
set is \(\Lambda_h=\{x:|\phi_x|\le h\}\), with connectivity defined by
nearest-neighbor occupied clusters. Large-scale Monte Carlo simulations locate a
finite-height transition at \(h_c=1.536(5)\): on the short-range side, the
connectivity length exhibits the essential BKT singularity, while for
\(h\ge h_c\) the system enters an extended critical phase with a continuously
varying connectivity exponent and wrapping probabilities strictly below
unity at every finite \(h\). Because deterministic crossing is recovered
only as \(h\to\infty\), this BKT picture bridges a finite-height
transition conjecture~\cite{aru_garban_sepulveda_2025} with rigorous bounds
for high-probability crossings at heights of order \(\sqrt{\ln\ln L}\)~\cite{gao_nolin_qian_2026}.
Here \(h^2\) acts as the analogue of the XY spin-wave stiffness, and
the effective ``vortices'' are encoded in geometric connectivity rather
than in spin-angle winding.

\begin{figure}[t]
    \centering
    \includegraphics[width=\linewidth]{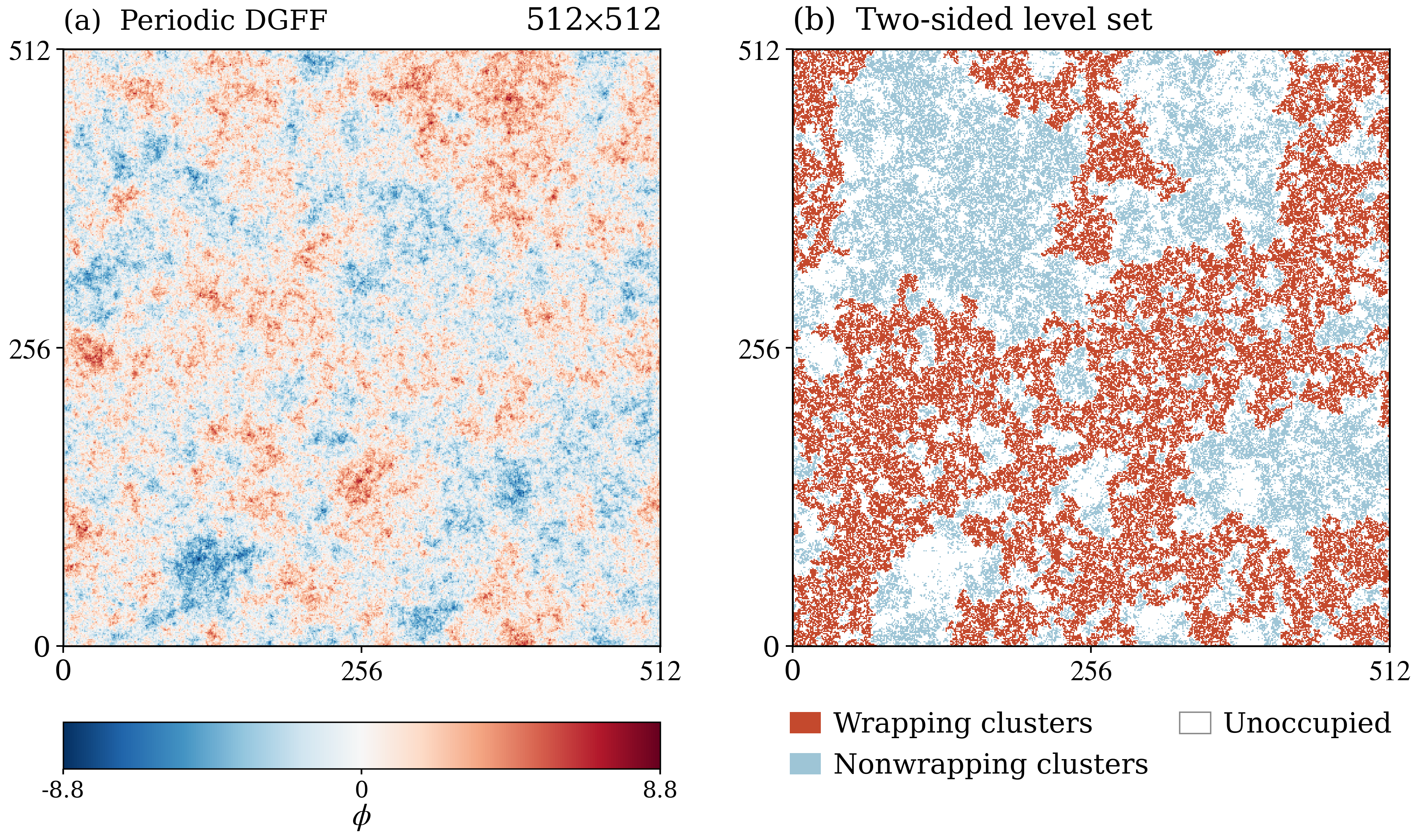}
    \caption{Two-sided level-set percolation of the DGFF on a
    \(512\times512\) square lattice with periodic boundary conditions.
    (a) A zero-mean field realization, colored by \(\phi\).
    (b) The occupied set $\Lambda_h=\{x:|\phi_x|\le h\}$
at this realization's first-wrapping threshold.
    Red: wrapping occupied clusters; light blue: nonwrapping occupied
    clusters; white: unoccupied sites.  For fixed \(h>0\), the mean occupied
    fraction satisfies \(\langle|\Lambda_h|\rangle/L^2\sim h/\sqrt{\ln L}\)
    as \(L\to\infty\). Thus the mean occupied fraction vanishes in the
    thermodynamic limit, even when macroscopic connectivity persists.}
    \label{fig1}
\end{figure}

We consider a two-dimensional discrete Gaussian free field (DGFF)
\(\phi=\{\phi_x\}\), where \(\phi_x\in\mathbb R\) is the height at
site \(x\) of a square lattice of linear size \(L\)
\cite{sheffield_2007}.  The field has Boltzmann weight
\(e^{-\mathcal H[\phi]}\), with dimensionless Hamiltonian
\begin{equation}
    \mathcal H[\phi]=\frac18\sum_{\langle x,y\rangle}
    (\phi_x-\phi_y)^2.
    \label{eq:hamiltonian}
\end{equation}
Here \(\langle x,y\rangle\) denotes a nearest-neighbor edge.
An explicit temperature can be absorbed into the field normalization
and is therefore omitted. In the main text we use periodic boundary
conditions and omit the zero Fourier mode, so that \(\sum_x\phi_x=0\)
in every realization.
For a height threshold \(h\ge0\), the two-sided level set (TSLS) is
\(   \Lambda_h=\{x:|\phi_x|\le h\} \).
Connected components of occupied nearest-neighbor sites define the
clusters. Figure~\ref{fig1}
illustrates a field realization and its occupied clusters.  The field exhibits
logarithmic correlations,
\(\langle\phi_x\phi_y\rangle\sim(2/\pi)\ln(L/|x-y|)\) for
\(1\ll|x-y|\ll L\), making this a strongly dependent site percolation
problem.  While
one-sided level-set percolation in \(\{x:\phi_x\le h\}\) already
exhibits unconventional critical behavior \cite{cao_santachiara_2021},
much less is known about two-sided connectivity.  Gao, Nolin, and Qian
proved that macroscopic crossings occur in the two-sided level set for
heights of order \(\sqrt{\ln\ln L}\), under Dirichlet boundary
conditions \cite{gao_nolin_qian_2026}. It is clear that connectivity decays exponentially for sufficiently
small \(h\), but the existence of a transition at a finite height
remains open \cite{gao_nolin_qian_2026}.  Aru, Garban, and
Sep\'ulveda conjectured a finite-height transition toward the
continuum-inspired benchmark \(h=\sqrt{\pi/2}\) in our normalization
\cite{aru_garban_sepulveda_2025}, but preliminary numerical simulations indicated a larger threshold \cite[Figure 1.1]{gao_nolin_qian_2026}. Below, we probe the lattice phase diagram numerically to determine the nature of this transition.

\begin{figure*}[t]
    \centering
    \includegraphics[width=\textwidth]{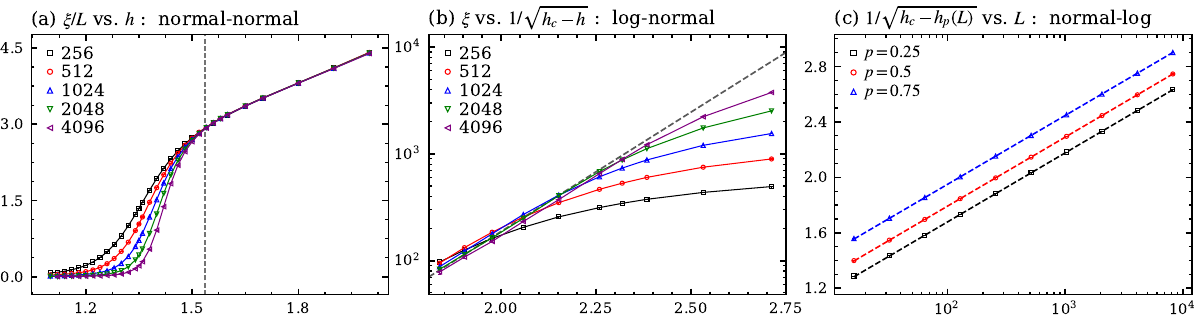}
    \caption{Connectivity-length evidence for BKT scaling and determination
    of the transition height. (a) Second-moment connectivity length
    $\xi_L/L$ versus occupation cutoff $h$ for the indicated sizes.
    (b) $\xi_L$ versus $(h_c-h)^{-1/2}$ on a semilogarithmic scale.
    The dashed line is the BKT reference
    $\xi_\infty=A\exp[b/\sqrt{h_c-h}]$; finite-size rounding produces
    departures as $\xi_L$ becomes comparable to $L$.
    (c) Linearized thresholds $[h_c-h_p(L)]^{-1/2}$ versus $L$ on a
    logarithmic horizontal axis, where $R_E[h_p(L),L]=p$ and $R_E$
    denotes wrapping in at least one periodic direction on a square
    torus. The quantiles are $p=0.25,0.50,0.75$; dashed lines show
    independent straight-line fits. The value $h_c=1.536$ is used in
    (b,c) and marked by the vertical dashed line in (a).}
    \label{fig:connectivity_thresholds}
\end{figure*}

\emph{Evidence for a BKT transition.---}
We first examine how the geometric connectivity evolves with
the height threshold \(h\). Specifically, we analyze the finite-size
scaling of the second-moment connectivity length \(\xi_L\), extracted
from the zero- and lowest-nonzero-momentum structure factors of the
pair-connectedness function [see Supplemental Material (SM)~\cite{supplemental_material}
for details]. In the short-range phase, the infinite-volume
connectivity length \(\xi_\infty\) is finite; once \(L\gg\xi_\infty\),
\(\xi_L\) saturates to \(\xi_\infty\) and \(\xi_L/L\to0\) as
\(L\to\infty\). The systematic decrease of \(\xi_L/L\) with \(L\)
at small \(h\) in Fig.~\ref{fig:connectivity_thresholds}(a) supports
this short-range behavior.

As \(h\) approaches a threshold \(h_c\) (determined below),
BKT theory predicts an exponential growth of
\(\xi_\infty\) governed by the essential singularity
\cite{kosterlitz_1974}
\begin{equation}
    \xi_\infty(h)
    \sim
    A\exp\!\left(\frac{b}{\sqrt{h_c-h}}\right),
    \label{eq:bkt_xi}
\end{equation}
with nonuniversal constants \(A,b>0\).
Figure~\ref{fig:connectivity_thresholds}(b) tests this scaling on a
semilogarithmic scale. For \(\xi_L\ll L\), 
\(\ln\xi_L\) grows nearly
linearly with \((h_c-h)^{-1/2}\), following Eq.~\eqref{eq:bkt_xi}
before finite-size rounding sets in as \(\xi_\infty\) approaches \(L\).

For \(h\ge h_c\), the BKT scenario predicts an extended critical
phase with algebraically decaying connectedness and infinite
\(\xi_\infty\), leaving \(L\) as the infrared cutoff.
Conformal finite-size scaling relates correlation-length amplitudes
to the continuously varying connectedness exponent \(\eta(h)\)~\cite{cardy_1984_fss}. 
We therefore expect \(\xi_L/L\to F[\eta(h)]\) for large \(L\), where \(F\) is a universal function for the given
geometry and boundary conditions.
Consistent with this prediction, the largest-size curves in
Fig.~\ref{fig:connectivity_thresholds}(a) nearly collapse onto a
nonzero, \(h\)-dependent curve for \(h\gtrsim1.54\).
Together with the essential singularity on the short-range side,
this extended scale-invariant regime provides strong evidence for
a BKT connectivity transition.

We next determine the threshold \(h_c\) quantitatively. Because \(h\) controls cluster connectivity, 
conventional thermodynamic BKT diagnostics, most notably the
Nelson--Kosterlitz jump in the helicity modulus
\cite{nelson_kosterlitz_1977}, cannot be applied here. Instead, we turn
to macroscopic geometric observables. 
For the BKT transition, the limiting crossing or wrapping probability
\(R_\infty(h)=\lim_{L\to\infty}R(h,L)\) jumps from zero 
to a finite and universal value \(0<R_c<1\) at \(h_c\).
Thus, we can locate \(h_c\) by tracking pseudocritical
thresholds \(h_p(L)\) defined by \(R[h_p,L]=p\) at fixed \(0<p<R_c\).
According to the finite-size scaling ansatz \(R(h,L)\simeq\Phi[\xi_\infty(h)/L]\)~\cite{pelissetto_vicari_2013},
fixing \(R=p\) gives \(\xi_\infty[h_p(L)]/L=\Phi^{-1}(p) = u_p >0\), so \(h_p(L)\)
approaches \(h_c\) from below. Substituting Eq.~\eqref{eq:bkt_xi}
into \(\xi_\infty[h_p(L)]=u_pL\) yields the inverse-log-squared drift
\begin{equation}
    h_c-h_p(L)\simeq\frac{b^2}{[\ln(L/L_{0})]^2},
    \label{eq:hc_scaling}
\end{equation}
where \(L_{0}\) is a non-universal constant.

We measure \(R_E(h,L)\), the probability of wrapping in at least one periodic direction of the square lattice,
which is already very close to 1 near $h_c$ (see SM).
Fits of \(h_p(L)\) at \(p=0.25,0.50,0.75\) to Eq.~\eqref{eq:hc_scaling} yield \(h_c=1.536(5)\) 
(fitting protocols and uncertainty analysis are detailed in SM). 
With fixed \(h_c\), Fig.~\ref{fig:connectivity_thresholds}(c) shows that
\([h_c-h_p(L)]^{-1/2}\) grows approximately linearly with \(\ln L\).
The independent linear fits for \(L\ge128\)  give the asymptotically common slope \(1/b\),
as predicted by Eq.~\eqref{eq:hc_scaling}.

\begin{figure*}[t]
    \centering
    \includegraphics[width=\textwidth]{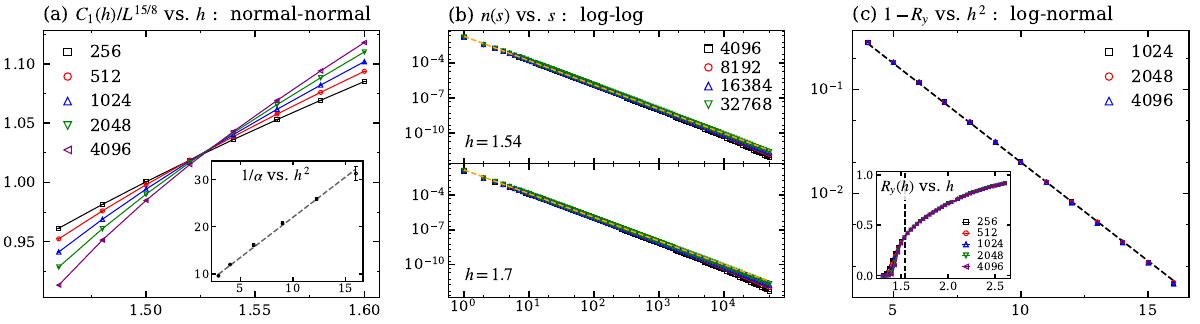}
    \caption{Cluster geometry and wrapping in the critical phase.
    (a) Rescaled spanning-cluster mass $\langle C_1(L,h)\rangle/L^{15/8}$
    versus $h$. Inset: $1/\alpha$ versus $h^2$, with $\alpha=2-d_f$
    and $d_f$ obtained from mass scaling.
    (b) Cluster-number density $n(s)$ at $h=1.54$ (upper) and $h=1.7$
    (lower), normalized per lattice site and per unit cluster size.
    Dashed lines show $s^{-\tau}$ with $\tau=1+2/d_f$ using the measured
    fractal dimensions.
    (c) Nonwrapping probability $1-R_y(h,L)$ versus $h^2$ on
    $L\times4L$ tori, with a logarithmic vertical axis. The dashed
    line is an exponential-in-$h^2$ reference. Inset: $R_y(h,L)$
    versus $h$; the vertical dashed line marks $h_c=1.536$.
    Symbols in all panels denote the indicated system sizes.}
    \label{fig3}
\end{figure*}

We now consider the extended critical phase (\(h \geq h_c\)), where the spanning-cluster mass scales as
\begin{equation}
    \langle C_1(L,h)\rangle\sim L^{d_f(h)},\qquad
    d_f(h)=2-\alpha(h).
    \label{eq:df_eta}
\end{equation}
with a continuously varying fractal dimension \(d_f(h)\).
Figure~\ref{fig3}(a) shows the rescaled mass \(\langle C_1(L,h)\rangle/L^{15/8}\), 
which gives an approximate intersection at \(h_c = 1.536(5) \).
At $h=1.54$ within one error bar of \(h_c\), the fit yields $d_f=1.8758(9)$,
giving  \(\eta=2\alpha =0.2484(18)\),  consistent with the BKT endpoint value \(1/4\). 
Table~\ref{tab:fractal_dimensions} lists the estimated fractal dimensions, 
where \(d_f(h)\) increases toward \(2\) for  large \(h\). 
The cluster-size distributions in Fig.~\ref{fig3}(b) exhibit power-law regimes compatible with
\(n(s)\sim s^{-\tau}\) and \(\tau=1+2/d_f\), and directly demonstrate critical behaviors.

\begin{table}[tb]
    \caption{Spanning-cluster fractal dimension at fixed height \(h\).
    Parentheses indicate the reported uncertainty in the last digits.}
    \label{tab:fractal_dimensions}
    \begin{ruledtabular}
    \addtolength{\tabcolsep}{-0.25pt}
    \begin{tabular}{ll|ll|ll|ll}
    \multicolumn{1}{c}{\(h\)} & \multicolumn{1}{c|}{\(d_f\)} &
    \multicolumn{1}{c}{\(h\)} & \multicolumn{1}{c|}{\(d_f\)} &
    \multicolumn{1}{c}{\(h\)} & \multicolumn{1}{c|}{\(d_f\)} &
    \multicolumn{1}{c}{\(h\)} & \multicolumn{1}{c}{\(d_f\)} \\
    \hline
    1.54 & 1.8758(9) & 1.60 & 1.8853(3) & 1.80 & 1.9037(2) & 2.50 & 1.938(1) \\
    1.56 & 1.8796(6) & 1.65 & 1.8910(2) & 1.90 & 1.9105(2) & 3.00 & 1.9517(7) \\
    1.58 & 1.8826(4) & 1.70 & 1.8958(2) & 2.00 & 1.9165(2) & 3.50 & 1.9613(6) \\
    \end{tabular}
    \end{ruledtabular}
\end{table}

At large \(h\), the inset of Fig.~\ref{fig3}(a) shows approximately
linear growth of \(1/\alpha\) with \(h^2\), suggesting \(\alpha\propto h^{-2}\). 
A heuristic explanation follows
from the loop-height picture \cite{cao_santachiara_2021}, in which
height changes across successive nested contours act as independent
steps \(\pm\Delta\). For a wide interval \([-h,h]\) with
\(h\gg\Delta\), the Brownian approximation gives the survival probability
after \(N\) steps as \(P_{\mathrm{surv}}(N)\propto\exp(-qN/h^2)\),
where \(q=\pi^2\Delta^2/8\). Combined with logarithmic contour nesting,
\(N\propto\ln L\), this suggests algebraic spatial scaling with an
exponent \(\alpha\propto 1/h^{2}\). 

The departures from a simple \(\alpha\propto1/h^2\) proportionality
at moderate \(h\) admit a natural renormalization-group (RG)
interpretation. In the XY model,
the long-distance correlation exponent, \(\eta_{\mathrm{XY}}=1/(2\pi K_R) \), is governed by the renormalized
stiffness \(K_R\) due to the screening of bound vortex--antivortex pairs.
Although the transition exhibits the universal
long-distance stiffness \(K_R=2/\pi\), the bare coupling
\(K_0 = J/T_{\mathrm{BKT}}\) is larger than $2/\pi$ and depends on
microscopic details~\cite{kosterlitz_1974,nelson_kosterlitz_1977}.
By analogy, we interpret \(h^2\)
as a bare coupling-like variable, up to a nonuniversal proportionality
factor; nonlinear renormalization of the effective long-distance
stiffness causes \(\alpha(h)\) to deviate from \(1/h^2\) at moderate
heights and renders the threshold \(h_c=1.536(5)\) nonuniversal, just like
\(T_{\mathrm{BKT}}\) in the XY model.

\emph{Consistency with rigorous crossing bounds.---}
The persistence of criticality for all \(h\ge h_c\) has a direct consequence for wrapping probabilities.
For a specified wrapping event on an \(L\times\rho L\) torus of fixed aspect ratio \(\rho\), write \(R(h;\rho)=\lim_{L\to\infty}R_L(h;\rho)\).
Below \(h_c\), \(R(h;\rho)=0\). For \(h \geq h_c\), however, 
from the conformally invariant criticality, we expect 
\begin{equation}
    0<R(h;\rho)<1,\qquad h_c\le h<\infty,
    \label{eq:R_critical}
\end{equation}
approaching unity only as \(h\to\infty\).
This absence of deterministic wrapping at finite height, \( R<1 \), 
parallels the Mermin--Wagner prohibition of true
long-range order at nonzero temperature \cite{mermin_wagner_1966}.

On square tori, Eq.~\eqref{eq:R_critical} is difficult to resolve because $R$
is already close to unity near \(h_c\). Tori elongated along one direction
provide a more sensitive probe. The inset of Fig.~\ref{fig3}(c)
displays \(R_y(h,L)\), the wrapping probability along the long
direction of an \(L\times4L\) torus,
which is a nontrivial curve below unity for \(h\ge h_c\).

We now  explain how the BKT physics is compatible with 
high-probability crossings at slowly growing heights~\cite{gao_nolin_qian_2026}:
for left-to-right crossings of the full Dirichlet box, 
\(1-P_L^{\mathrm D}(u\sqrt{\ln\ln L})=O[(\ln L)^{-c_0u^2}]\) for large \(u\). 
To compare with our periodic
system, write
\(P_L(h)=R_y(h,L)\) and \(P_\infty(h)=R_{y,\infty}(h)\).
Figure~\ref{fig3}(c) plots the measured
\(1-P_L(h)\) for several sizes. Their close agreement and approximately
linear semilogarithmic trend motivate the large-height form
\(1-P_\infty(h)\simeq C e^{-ah^2}\), with \(C,a>0\). 
As suggested by the BKT critical phase~\cite{kosterlitz_1974}, 
finite-size corrections for $h> h_c$ behave as 
\(P_\infty(h)-P_L(h)\simeq B L^{-\omega}\), with \(\omega>0\). 
Then with \(h=h_L=u\sqrt{\ln\ln L}\), we have
\begin{equation}
1-P_L(h) \simeq 1-P_\infty(h)+ B L^{-\omega} \simeq  C e^{-ah^2}=C(\ln L)^{-au^2}.
\label{eq:wrapping_log_tail}
\end{equation} 
This has the same logarithmic-power form as the rigorous upper bound~\cite{gao_nolin_qian_2026},
although the boundary conditions and events differ and their constants
need not coincide.  

Under zero-pinned Dirichlet boundary conditions, however, our numerical results
indicate a sharp transition in the crossing probability (see SM). We
expect that, in the \(L\to\infty\) limit, this probability vanishes
for \(h<h_c\), takes a value strictly between zero and one at \(h_c\),
and equals unity for \(h>h_c\). An analogy is provided by the BKT phase
of the 2D XY model: fixing the boundary spins in a common direction
induces a magnetization in the interior that decays algebraically with
distance from the boundary, without producing bulk long-range order
\cite{berche_xy}. In the DGFF, pinning the boundary height to zero
suppresses nearby field fluctuations and enhances connectivity near the
boundary, thereby promoting macroscopic crossings without requiring
long-range order in the bulk.

In summary, our results establish a unified BKT framework for two-sided
level-set percolation of the two-dimensional DGFF. The collapse of
\(\xi_L/L\) above \(h_c\), together with the essential singularity of
\(\xi_\infty\) and the inverse-log-squared drift of pseudocritical
thresholds, pinpoints an infinite-order transition
at \(h_c=1.536(5)\) into an extended critical phase with continuously
varying exponents. Within this picture, \(h^2\) acts as a bare lattice
stiffness that renormalizes, naturally explaining why \(h_c\) need not equal
\(\sqrt{\pi/2}\) and why $\eta$ deviates from the asymptotic $1/h^2 $ form at moderate \(h\). 
Moreover, the limiting wrapping probability
remains strictly below unity at every finite \(h\ge h_c\), 
and the Gaussian large-\(h\) tail recovers the
logarithmic-power form of rigorous crossing bounds along
\(h\sim\sqrt{\ln\ln L}\) \cite{gao_nolin_qian_2026}.

A striking feature of two-sided DGFF level-set percolation is the emergence of
BKT behavior from a purely spin-wave Hamiltonian.
If an effective vortex description applies here, the corresponding
objects would have to be purely geometric, arising from connectivity rather than
spin-angle winding. In the XY Coulomb-gas description, vortices are magnetic
charges whose insertion operators become marginal, with scaling dimension
\(x_v=2\), at the BKT transition \cite{kosterlitz_1974}; in loop Coulomb gases,
magnetic insertions create interface legs, and the four-leg perturbation is
marginal at the \(n=2\) endpoint of the nonintersecting \(O(n)\) loop model
\cite{guo_blote_2011}. For planar percolation, four interface legs separate four
alternating occupied and dual-vacant arms, a configuration realized around bulk
pivotal sites whose occupation change can create or destroy a macroscopic
crossing \cite{garban_pete_schramm_2013}. We therefore speculate that analogous
pivotal points are natural candidates for the geometric vortices of two-sided
DGFF percolation.
A careful assessment of this hypothesis, and the construction of an
explicit effective field theory for this infinite-order percolation transition,
are left for future work.

Finally, our Dirichlet lattice findings (see SM \cite[Sec.\ III]{supplemental_material}) allow us to compare with
continuum two-valued local sets (TVS) of the zero-boundary GFF
\cite{aru_sepulveda_2018}. 
The symmetric TVS \(A_{-a,a}\) is heuristically the set of points reachable from the boundary along paths staying within \([-a,a]\), and it inspired the $\sqrt{\pi/2}$ threshold conjecture for TSLS in \cite[Remark 1]{aru_garban_sepulveda_2025}. The continuum TVS exhibits three regimes separated by two thresholds
\cite{aru_sepulveda_2018}, with Hausdorff dimension
\(d_{\mathrm{TVS}}(a)=2-\pi/(4a^2)\) when it exists
\cite{schoug_sepulveda_viklund_2019}: for \(a<\sqrt{\pi/2}\), no such
set exists; for \(\sqrt{\pi/2}\le a<\sqrt{2\pi}\)
(\(3/2\le d_{\mathrm{TVS}}<15/8\)), two prescribed boundary points are
not connected through the interior; and for \(a\ge\sqrt{2\pi}\)
(\(15/8\le d_{\mathrm{TVS}}<2\)), they connect through the interior
with probability one. On the lattice, by contrast, our simulations
indicate only two phases separated by a single threshold: a short-range phase for \(h<h_c\), and an extended
critical phase for \(h\ge h_c\) in which 
Dirichlet crossing probabilities
appear to approach unity for \(h>h_c\). The apparent absence of an
intermediate phase on the lattice points to a qualitative difference
between the discrete TSLS and the continuum TVS.
Remarkably, at $h_c$ (well below $\sqrt{2\pi}$) the TSLS spanning cluster acquires a fractal dimension equal to the exact value \(15/8\) of the TVS \(A_{-a,a}\) at height $a= \sqrt{2\pi}$ (which is the same as the conformal loop ensemble \(\mathrm{CLE}_4\) gasket).
It remains an interesting question to analyze analogies and differences between TSLS and TVS (see e.g.\ \cite[Remark 1.12]{gao_nolin_qian_2026} for a discussion).

\begin{acknowledgments}
SW and YD acknowledge support from the National Natural Science Foundation of China (NSFC) under Grant No. 12275263, as well as the Quantum Science and Technology National Science and Technology Major Project (Grant No. 2021ZD0301900). PN is partially supported by a GRF grant from the Research Grants Council of the Hong Kong SAR (project 11312325). WQ is partially supported by a GRF grant from the Research Grants Council of the Hong Kong SAR (project 17304126).
\end{acknowledgments}

\bibliographystyle{apsrev4-2}
\nocite{le-jan,SW2012,MR2883398,MR2802511,MR3262488,newman_ziff_2000}
\bibliography{references}

\end{document}


\maketitle
\vspace{-1.5em}
\section{Normalization convention and sampling algorithm}
\label{sec:sampling}

\subsection{Normalization convention}

In the main text, the two-dimensional DGFF \(\phi=\{\phi_x\}\) on an
\(L\times L\) square lattice has Boltzmann weight \(e^{-\mathcal H[\phi]}\)
with Hamiltonian
\begin{equation}
    \mathcal H[\phi]
    = \frac{1}{8}\sum_{\langle x,y\rangle}(\phi_x-\phi_y)^2.
    \label{eq:sm_hamiltonian}
\end{equation}
For Dirichlet boundary conditions on a finite domain \(D\), the sum in
Eq.~\eqref{eq:sm_hamiltonian}
includes all edges with one endpoint in \(D\) and the other on the
boundary \(\partial D\), where the field is fixed to \(\phi_y=0\).
Under this convention, the covariance is identically the discrete-time
simple random walk (SRW) Green's function,
\begin{equation}
    \langle \phi_x \phi_y \rangle = G_{\mathrm{SRW}}(x,y),
\end{equation}
which measures the expected number of visits to \(y\) by a walk started at
\(x\) before exiting \(D\). This normalization fixes the prefactor in the
bulk asymptotic \(\langle\phi_x\phi_y\rangle\sim(2/\pi)\ln(L/|x-y|)\)
for \(1\ll|x-y|\ll L\), with single-site variance
\(\langle\phi_x^2\rangle\sim(2/\pi)\ln L\). Under the main text's
zero-mean periodic boundary conditions (\(\sum_x\phi_x=0\)), the covariance
is given by the zero-mean periodic Green's function and obeys the same
bulk logarithmic scaling.

In the scaling limit on a planar domain \(D\) with Dirichlet boundaries,
this convention corresponds to the continuum GFF \(\Phi\) with action
\begin{equation}
    S[\Phi] = \frac{1}{8}\int_D |\nabla\Phi(x)|^2\,\mathrm d^2x,
\end{equation}
whose covariance is
\(G_D(x,y)\sim(2/\pi)\ln(1/|x-y|)\) as
\(x\to y\). The centered occupation
field of the critical (\(c=1\)) Brownian loop soup in \(D\)
has the same law as the renormalized square
\(\frac12:\!\Phi^2\!:\) through Le Jan's isomorphism theorem \cite{le-jan}, while the outer boundaries of its outermost loop
clusters form the conformal loop ensemble \(\mathrm{CLE}_4\)
\cite{SW2012}. In the
Miller--Sheffield coupling between \(\mathrm{CLE}_4\) and the zero-boundary
GFF, \(\mathrm{CLE}_4\) loops act as level lines across which the
local-set harmonic extension jumps by \(\pm2\lambda\). In our
normalization, the height-gap parameter is
\begin{equation}
    \lambda = \sqrt{\frac{\pi}{2}}, \qquad 2\lambda = \sqrt{2\pi}.
\end{equation}
Symmetric two-valued local sets \(A_{-a,a}\) exist for
\(a\ge\lambda=\sqrt{\pi/2}\) with Hausdorff dimension
\(d_{\mathrm{TVS}}(a)=2-\lambda^2/(2a^2)=2-\pi/(4a^2)\) \cite{aru_sepulveda_2018}, recovering
the \(\mathrm{CLE}_4\)-gasket dimension \(d_{\mathrm{TVS}}(2\lambda)=15/8\)
at \(a=2\lambda\) \cite{MR2883398,MR2802511}.

Under a linear field rescaling \(\phi\mapsto\kappa\phi\), the covariance
scales by \(\kappa^2\) and all height thresholds (\(h\), \(a\), and
\(\lambda\)) scale by \(\kappa\), leaving ratios such as \(\lambda/a\)
invariant. Table~\ref{tab:sm_normalizations} summarizes the conversions
between our SRW convention (\(\kappa=1\)), the standard physics Laplacian
convention (\(\kappa=1/2\)), and the probability unit-logarithm convention
(\(\kappa=\sqrt{\pi/2}\)).

\begin{table}[htbp]
    \caption{GFF normalization conventions, with
    \(\mathcal H=K\sum_{\langle x,y\rangle}(\phi_x-\phi_y)^2\)
    and \(G(r)\sim g\ln(L/r)\) in the bulk (\(1\ll r\ll L\)).}
    \label{tab:sm_normalizations}
    \centering
    \small
    \renewcommand{\arraystretch}{1.25}
    \begin{tabular}{lccc}
    \hline
    Convention & \(K\) & \(g\) & \(\lambda\) \\
    \hline
    This work (SRW) & \(1/8\) & \(2/\pi\) & \(\sqrt{\pi/2}\) \\
    Unit Laplacian & \(1/2\) & \(1/(2\pi)\) & \(\sqrt{\pi/8}\) \\
    Unit logarithm & \(1/(4\pi)\) & \(1\) & \(\pi/2\) \\
    \hline
    \end{tabular}
\end{table}

\subsection{Sampling algorithm}
\emph{Periodic boundaries.---}We sample the periodic field directly in Fourier
space. On a \(W\times H\) torus, let \(N=WH\) and
\(\mathbf k=(2\pi p/W,2\pi q/H)\), with \(p\in\{0,\ldots,W-1\}\),
\(q\in\{0,\ldots,H-1\}\), and \((p,q)\ne(0,0)\). For each such mode
we draw independent standard normal variables \(u_{\mathbf k},v_{\mathbf k}\)
and set
\begin{equation}
    z_{\mathbf k}
    =\sqrt{\frac{N}{\varepsilon_{\mathbf k}}}\,(u_{\mathbf k}+iv_{\mathbf k}),
    \qquad
    \varepsilon_{\mathbf k}=\sin^2(k_x/2)+\sin^2(k_y/2).
    \label{eq:sm_fourier_sample}
\end{equation}
Distinct modes are sampled independently, including \(\mathbf k\) and
\(-\mathbf k\) when they are distinct. Taking
\(\phi_x=N^{-1}\operatorname{Re}\sum_{\mathbf k\ne\mathbf 0}
z_{\mathbf k}e^{i\mathbf k\cdot x}\) reproduces the covariance of
Eq.~\eqref{eq:sm_hamiltonian} with zero spatial mean in every realization.

\emph{Dirichlet boundaries.---}From a periodic realization \(\phi\), we extract
an \((L+2)\times(L+2)\) box consisting of an \(L\times L\) interior \(D\)
surrounded by a one-site boundary frame \(\partial D\), and subtract the
discrete harmonic extension \(u\) of \(\phi|_{\partial D}\) into \(D\):
\(u_x=\frac{1}{4}\sum_{y\sim x}u_y\) for \(x\in D\) (with \(y\sim x\)
denoting nearest neighbors) and \(u_x=\phi_x\) for \(x\in\partial D\).
We solve for \(u\) on the interior grid via a two-dimensional type-I
discrete sine transform. The difference \(\phi-u\) vanishes on
\(\partial D\) and follows the exact zero-Dirichlet DGFF law by the
domain Markov property. Checking its normalization against the exact
site variances \(G_{\mathrm{SRW}}(x,x)\) over \(10^6\) realizations at
each interior size \(L\in\{4,8,16,32,64,128\}\) yields a mean absolute
relative error across interior sites of \(0.110\%\) to \(0.132\%\).

At height $h$, the occupied sites form $\Lambda_h=\{x:|\phi_x|\le h\}$;
its nearest-neighbor connected components are the occupied clusters.

\section{Connectivity length}
\label{sec:connectivity}

\subsection{Second-moment estimator}
Two sites may both be occupied without belonging to the same cluster.
To measure geometric connectedness, assign each occupied cluster
$C_j$ an independent label $s_j=\pm1$ with equal probability. Set
$\sigma_x=s_j$ for $x\in C_j$ and $\sigma_x=0$ outside $\Lambda_h$.
At fixed cluster configuration, averaging over labels gives
\begin{equation}
    \mathbb E_s[\sigma_x\sigma_y\mid\{C_j\}]
    =\mathbf 1_{\{x,y\text{ belong to the same occupied cluster}\}}.
\end{equation}
Further averaging over field realizations yields
$\langle\sigma_x\sigma_y\rangle=G_{\mathrm{conn}}(x,y)
=\Pr(x\leftrightarrow y\text{ in }\Lambda_h)$.
Thus the auxiliary two-point function measures cluster connectedness,
not merely joint occupation.

For a square $L\times L$ torus with unit lattice spacing, define
\begin{equation}
    S(k)=L^{-2}\left\langle
    \left|\sum_x\sigma_x e^{ik\cdot x}\right|^2
    \right\rangle,
\end{equation}
where the average includes both fields and cluster labels. At each
height we draw one sign per occupied cluster, including any wrapping
clusters, and use the same signs for both Fourier modes.
The second-moment connectivity length is
\begin{equation}
    \xi_L=\frac{1}{2\sin(\pi/L)}
    \left[\frac{S(0)}{S(k_{\min})}-1\right]^{1/2},
    \qquad k_{\min}=(0,2\pi/L).
    \label{eq:xi}
\end{equation}
We use the $y$ direction only. At each $(L,h)$ we average the squared
Fourier amplitudes over realizations before taking their ratio.
We obtain the standard error of $\xi_L$ by first-order propagation
through Eq.~\eqref{eq:xi}, using the full covariance matrix of the
two means estimated from the paired squared amplitudes.

\subsection{Finite-size effects in the critical phase}
\begin{figure}[!htbp]
\centering
\includegraphics[width=3.8in]{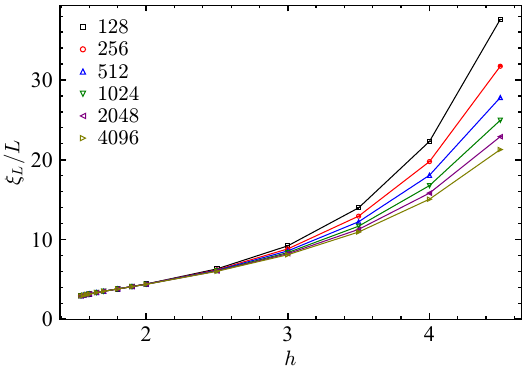}
\caption{Second-moment connectivity length $\xi_L/L$ versus height
threshold $h$ on periodic $L\times L$ lattices. Symbols denote the
indicated side lengths; error bars show one standard error.}
\label{fig:large_height_connectivity}
\end{figure}

The curves of $\xi_L/L$ nearly coincide at moderate heights but separate
as $h$ increases [Fig.~\ref{fig:large_height_connectivity}]. For
$L=1024$, $2048$, and $4096$, every pair agrees within two combined
standard errors at each sampled height from $1.56$ to $1.90$.
At $h=4$, in contrast, $\xi_L/L$ decreases from $25.780(23)$ on the
$64\times64$ torus to $15.055(10)$ on the $4096\times4096$ torus.

\begingroup
\emergencystretch=1em
At such large cutoffs, the field fluctuations remain small compared to $h$
across all simulated system sizes. On the zero-mean square torus, the single-site variance
is $\sigma^2(L)=\langle\phi_x^2\rangle=(2/\pi)\ln L+c_0+o(1)$,
with $c_0\simeq0.195$ in our normalization. The mean occupied fraction
is therefore $\operatorname{erf}\!\bigl(h/[\sqrt{2}\,\sigma(L)]\bigr)$.
At $h=1.6$, it decreases from $65.7\%$ at $L=64$ to $50.5\%$ at
$L=4096$: a substantial fraction of the field lies outside the window
on both lattices. At $h=4$, by contrast, the window contains $98.23\%$
of the sites on average at $L=64$ and still contains $91.22\%$ at
$L=4096$. Thus even the largest torus samples a densely occupied regime.\par
\endgroup

To estimate the sizes involved, let $L_\sigma(h)$ denote the side
length at which the rms field fluctuation reaches the cutoff,
$\sigma(L_\sigma)=h$. At large $h$,
\begin{equation}
    \ln L_\sigma(h)=\frac{\pi}{2}(h^2-c_0)+o(1).
\end{equation}
At $h=1.6$, this scale is about $40$ lattice spacings, well within
our simulated range; at $h=4$, it is about $6\times10^{10}$.
Observing the saturated plateau of $\xi_L/L$ at large $h$ is therefore
computationally infeasible, leaving $\xi_L/L$ in a pre-asymptotic
regime across all simulated sizes.

\section{Crossing and wrapping probabilities}
\label{sec:threshold}

\subsection{Events and sample thresholds}
For Dirichlet boundary conditions, a crossing is an occupied path within
the $L\times L$ interior $D$ connecting its left and right columns;
endpoints may lie anywhere on those columns, and the fixed zero-height
boundary frame $\partial D$ is excluded. On a torus, $R_E$ is the
probability that an occupied cluster contains a closed path with nonzero
winding, and $R_2$ is the probability that a single cluster contains two
closed paths with linearly independent winding vectors. On the $L\times4L$
torus, $R_y$ is the probability of wrapping along the long axis (winding
vector $(0,n)$, $n\ne0$).

For each realization, we sort the sites in order of increasing $|\phi_x|$,
activate them sequentially, and merge each with its occupied neighbors~\cite{newman_ziff_2000}.
Recording the threshold height $H_{\mathcal E}$ at which the chosen
crossing or wrapping event $\mathcal E$ first occurs yields both the
fixed-height event probability $R(h,L)=\Pr(H_{\mathcal E}\le h)$ and
the fixed-probability threshold $h_p(L)$ at which a fraction $p$ of
realizations exhibit the event.

\subsection{Determination of \texorpdfstring{$h_c$}{hc} from thresholds at fixed probability}
\label{sec:quantile_fits}
For each event and system size $L$, we sort the heights of first occurrence
$H_{\mathcal E}$ from $N$ independent realizations
(Table~\ref{tab:threshold_samples}) and take the $\lceil Np\rceil$th
value as the empirical threshold $\widehat h_p(L)$. Its statistical
uncertainty $\sigma_{p,L}$ is estimated as the standard deviation across
bootstrap resamplings of the realizations.

\begin{table}[htbp]
\centering
\small
\begin{tabular}{llrr}
\hline
Boundary condition & Geometry & $L$ & Samples per size \\
\hline
Dirichlet & Square & $16$ to $2048$ & $1{,}000{,}000$ \\
Dirichlet & Square & $4096$ to $8192$ & $1{,}100{,}000$ \\
Dirichlet & Square & $16384$ & $250{,}000$ \\
Dirichlet & $L\times4L$ & $16$ to $4096$ & $1{,}000{,}000$ \\
Periodic & $L\times L$ & $16$ to $2048$ & $2{,}000{,}000$ \\
Periodic & $L\times L$ & $4096$ to $8192$ & $1{,}100{,}000$ \\
Periodic & $L\times4L$ & $16$ to $4096$ & $1{,}000{,}000$ \\
\hline
\end{tabular}
\caption{Number of realizations per size for the threshold fits.
Successive sizes in each range differ by a factor of two. The fits use
$p=0.25,0.50,0.75$ for wrapping on the square torus ($R_E$)
and for Dirichlet crossings, and $p=0.25$ for wrapping on the
rectangular torus ($R_y$).}
\label{tab:threshold_samples}
\end{table}

Let $R_c$ denote the limiting event probability at $h_c$. For $h<h_c$,
fixing the event probability at $0<p<R_c$ then fixes the scaling ratio
$L/\xi_\infty(h)$ to leading order. Inverting the essential BKT
divergence $\xi_\infty(h)\propto\exp(b/\sqrt{h_c-h})$ yields a
threshold shift proportional to the inverse square of the logarithm of system size,
\begin{equation}
    h_c-h_p(L)\simeq\frac{b^2}{[\ln(L/L_0)]^2}.
    \label{eq:fit_threshold}
\end{equation}
For each event and quantile, we fit the asymptotic threshold $h_c^{\rm fit}$
together with $b>0$ and $0<L_0<L_{\min}$ directly to $\widehat h_p(L)$
over $L\ge L_{\min}$ by weighted least squares with weights
$1/\sigma_{p,L}^2$.

\begin{table}[htbp]
\centering
\small
\setlength{\tabcolsep}{3pt}
\begin{tabular}{@{}ll*{4}{lc}@{}}
\hline
 & & \multicolumn{2}{c}{$L_{\min}=64$} & \multicolumn{2}{c}{$L_{\min}=128$} & \multicolumn{2}{c}{$L_{\min}=256$} & \multicolumn{2}{c}{$L_{\min}=512$} \\
\cline{3-4}\cline{5-6}\cline{7-8}\cline{9-10}
Event & \multicolumn{1}{c}{$p$} &
\multicolumn{1}{c}{$h_c^{\rm fit}$} & \multicolumn{1}{c}{$\chi^2/\mathrm{DOF}$} &
\multicolumn{1}{c}{$h_c^{\rm fit}$} & \multicolumn{1}{c}{$\chi^2/\mathrm{DOF}$} &
\multicolumn{1}{c}{$h_c^{\rm fit}$} & \multicolumn{1}{c}{$\chi^2/\mathrm{DOF}$} &
\multicolumn{1}{c}{$h_c^{\rm fit}$} & \multicolumn{1}{c@{}}{$\chi^2/\mathrm{DOF}$} \\
\hline
$R_E$ & 0.25 & 1.5359(2) & 0.80 & 1.5358(2) & 1.00 & 1.5358(3) & 1.31 & 1.5358(5) & 1.97 \\
 & 0.50 & 1.5363(2) & 0.38 & 1.5363(3) & 0.47 & 1.5365(4) & 0.41 & 1.5364(6) & 0.60 \\
 & 0.75 & 1.5367(3) & 1.82 & 1.5368(4) & 2.23 & 1.5376(6) & 1.68 & 1.5380(9) & 2.36 \\
$R_y$ & 0.25 & 1.538(3) & 1.07 & 1.534(5) & 1.11 & 1.536(8) & 1.63 & 1.57(3) & 0.01 \\
Dirichlet & 0.25 & 1.5398(2) & 2.59 & 1.5390(3) & 0.49 & 1.5388(4) & 0.45 & 1.5389(6) & 0.57 \\
 & 0.50 & 1.5427(3) & 3.85 & 1.5414(4) & 0.38 & 1.5410(6) & 0.31 & 1.5411(9) & 0.42 \\
 & 0.75 & 1.5522(7) & 7.35 & 1.5487(9) & 1.77 & 1.546(1) & 0.26 & 1.545(2) & 0.06 \\
\hline
\end{tabular}
\caption{Fitted thresholds and reduced $\chi^2$ values ($\chi^2/\mathrm{DOF}$) as the
minimum size is raised. The number of degrees of freedom is $\mathrm{DOF}=n_L-3$, where
$n_L$ is the number of fitted lattice sizes.
The maximum size is $8192$ for $R_E$, $4096$ for $R_y$, and $16384$
for Dirichlet crossings. Parentheses give one statistical standard
error from the fit covariance.}
\label{tab:threshold_fits}
\end{table}

\begin{figure}[H]
\centering
\includegraphics[width=4.15in]{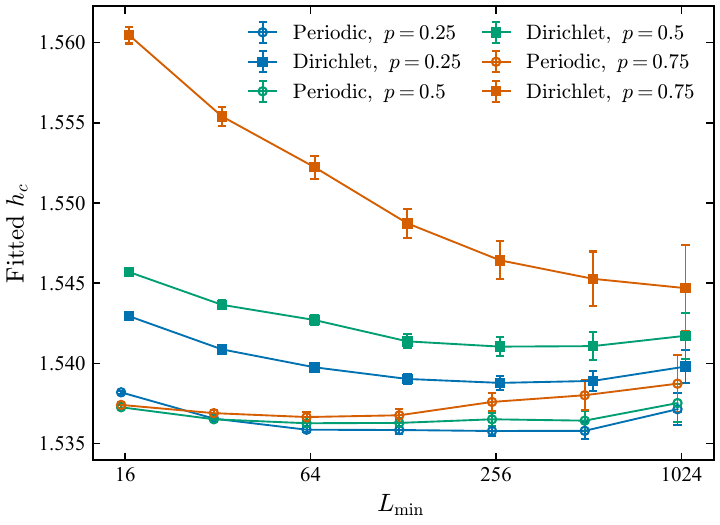}
\caption{Fitted threshold $h_c^{\rm fit}$ versus $L_{\min}$ for
wrapping on the square torus (open circles) and square Dirichlet crossings
(filled squares) at the indicated probabilities $p$. Error bars show
one statistical standard error.}
\label{fig:threshold_stability}
\end{figure}

To assess sensitivity to subleading corrections to scaling,
Table~\ref{tab:threshold_fits} and Fig.~\ref{fig:threshold_stability}
track $h_c^{\rm fit}$ as the lower cutoff $L_{\min}$ is raised at fixed
maximum size. For wrapping on the square torus $R_E$, the estimates at
$p=0.25$ and $0.50$ remain stable near $1.536$ across all $L_{\min}$,
whereas at $p=0.75$, closer to $R_c$ and more sensitive to subleading
corrections, $h_c^{\rm fit}$ drifts upward to $1.5380(9)$
at $L_{\min}=512$. Because these systematic shifts across $p$ and
$L_{\min}$ exceed the individual statistical errors, we quote
$h_c=1.536(5)$ for periodic boundaries, assigning the $\pm0.005$
uncertainty conservatively from the spread of fits. Wrapping along the long axis $R_y$ of the $L\times4L$
torus gives a consistent but noisier estimate, while the square Dirichlet
estimates show stronger drift as $p$ and $L_{\min}$ vary.

\subsection{Wrapping at fixed height on square and elongated tori}
\label{sec:wrapping}
\begin{figure}[H]
\centering
\includegraphics[width=\linewidth]{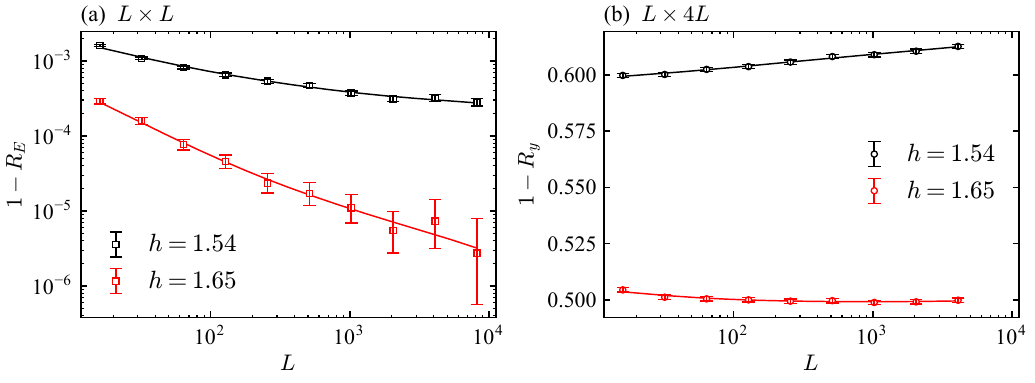}
\caption{Nonwrapping probability at fixed height versus short side $L$.
(a) No wrap in either direction on the square torus (squares, logarithmic
vertical scale). (b) No wrap along the long direction on the $L\times4L$
torus (circles, linear vertical scale).}
\label{fig:fixed_height_wrapping}
\end{figure}

Near the estimated threshold, at $h=1.54$, the square-torus nonwrapping
probability $1-R_E$ decreases from $1.61(3)\times10^{-3}$
at $L=16$ to $2.80(16)\times10^{-4}$ at $L=8192$
[Fig.~\ref{fig:fixed_height_wrapping}(a)], where parentheses denote one
binomial standard error. At $h=1.65$, only 8 and 3
of $1.1\times10^6$ realizations failed to wrap at $L=4096$ and $8192$,
respectively. At $L=8192$ this corresponds to $1-R_E=2.7\times10^{-6}$
(exact $95\%$ binomial interval: $5.6\times10^{-7}$ to $8.0\times10^{-6}$).
With only a handful of
nonwrapping realizations per million samples, these square-torus data
cannot resolve whether $1-R_E$ saturates at a nonzero value as
$L\to\infty$.

Long-direction wrapping on the $L\times4L$ torus provides a more
sensitive probe [Fig.~\ref{fig:fixed_height_wrapping}(b)]. At $h=1.54$,
$1-R_y$ rises from $0.5998(5)$ to $0.6127(5)$ between $L=16$ and $4096$;
at $h=1.65$ it remains close to one half, with $0.5044(5)$ and $0.4998(5)$
at the same two sizes.
Thus nonwrapping remains readily measurable at both heights in the
elongated geometry.

\subsection{Long-direction crossings under Dirichlet boundary conditions}
\label{sec:dirichlet_elongated}

To examine the effect of boundary conditions, we compare connectivity along the long direction of an $L\times4L$ rectangle. On the torus we measure the long-direction wrapping probability $R_y$. With Dirichlet boundaries, we instead measure $P_y^{\mathrm D}$, the probability that an occupied path joins the two short sides of the rectangle through interior sites.

\begin{figure}[htbp]
\centering
\includegraphics[width=\linewidth]{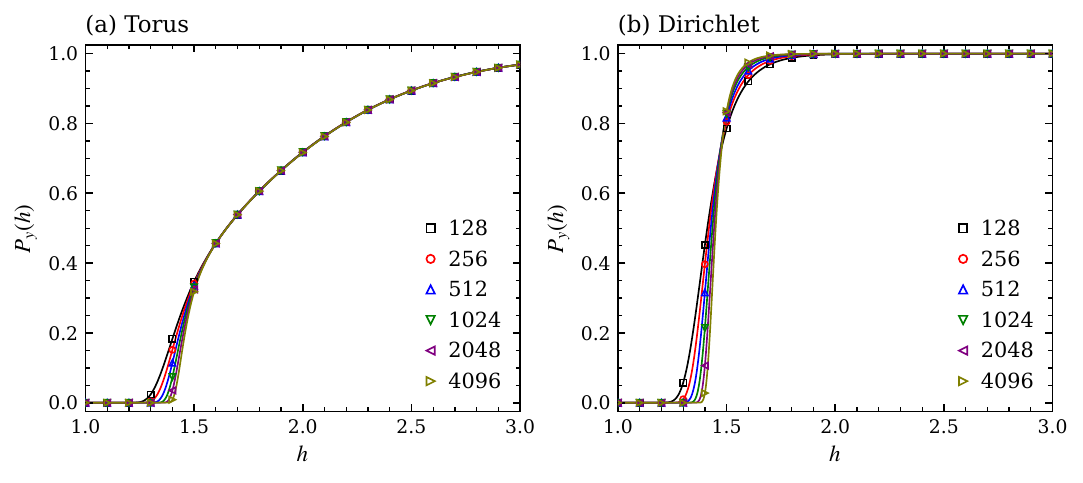}
\caption{Long-direction connectivity probability \(P_y(h)\) versus
height threshold \(h\) on \(1:4\) rectangles: (a) torus wrapping,
\(P_y=R_y\), and (b) Dirichlet crossing, \(P_y=P_y^{\mathrm D}\).
While the torus curves nearly collapse above the onset region, the
Dirichlet curves sharpen strongly with \(L\).}
\label{fig:dirichlet_py}
\end{figure}

Figure~\ref{fig:dirichlet_py} shows \(P_y(h)\) across the transition
region. Above the onset near \(h_c\), the periodic torus curves nearly
coincide for different \(L\), forming a smooth
\(h\)-dependent curve strictly below unity. Under Dirichlet
boundaries, by contrast, \(P_y(h)\) sharpens markedly with increasing
\(L\): curves cross near the transition region and rise rapidly toward
unity for \(h>h_c\).

\begin{figure}[htbp]
\centering
\includegraphics[width=\linewidth]{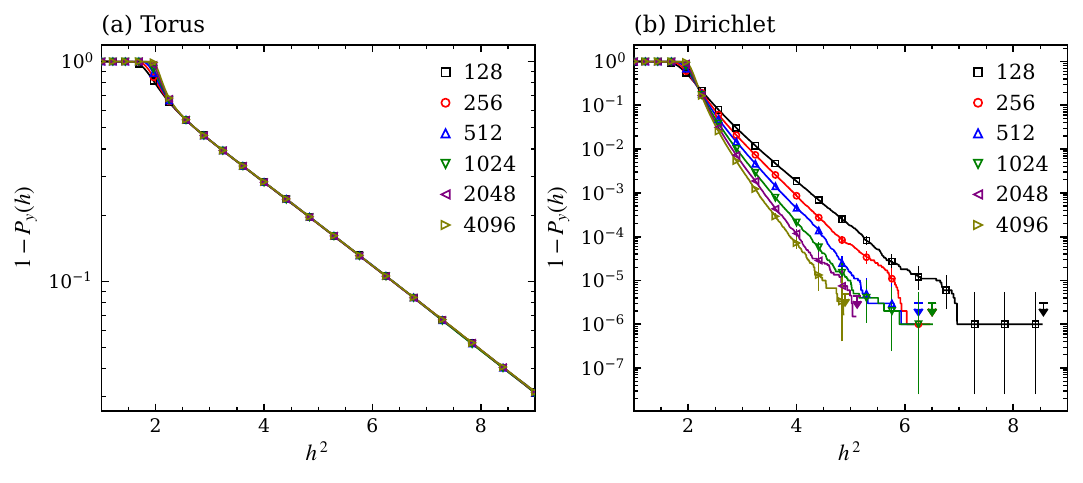}
\caption{Noncrossing probability \(1-P_y(h)\) versus \(h^2\) on a
semilogarithmic scale for the same \(L\times 4L\) systems as in
Fig.~\ref{fig:dirichlet_py}: (a) torus and (b) Dirichlet
boundaries. Error bars indicate sampling uncertainty; downward arrows
denote upper bounds where no noncrossing realizations were observed.}
\label{fig:dirichlet_tail}
\end{figure}

This contrast is even clearer in the noncrossing probability
\(1-P_y(h)\) plotted against \(h^2\) on a semilogarithmic scale
[Fig.~\ref{fig:dirichlet_tail}]. On the torus, the data for all
simulated sizes collapse closely onto a single exponential-in-\(h^2\)
decay, consistent with a nonunit limiting wrapping probability at every
finite \(h\ge h_c\). Under Dirichlet boundaries, \(1-P_y(h)\)
decreases systematically with \(L\) for \(h>h_c\), with an increasingly
steep decay at larger \(h^2\).

\section{Cluster geometry in the critical phase}
\label{sec:critical}

\subsection{Spanning-cluster mass and fractal dimension}
For each realization, we increase the occupation cutoff and identify the
first cluster to wrap around the torus in any direction. At observation
height $h$, $C_1$ is the number of sites in the occupied cluster that
contains this first wrapping cluster, including any sites gained through
subsequent growth or mergers up to $h$. Realizations that have not wrapped
by $h$ are excluded from $\langle C_1\rangle$.
At each fixed height $h$, we fit this conditional mean to
\begin{equation}
    \langle C_1(L,h)\rangle=L^{d_f(h)}\bigl(A+B L^{-\omega}\bigr),
\end{equation}
where $\omega>0$ is the correction-to-scaling exponent.
Table~\ref{tab:fractal_dimensions} lists the fitted dimensions.
The measured $d_f$ increases with $h$,
approaching the spatial dimension $2$. At $h=1.54$, near the estimated
transition, $d_f=1.8758(9)$ is consistent with $15/8=1.875$ within the
quoted uncertainty. 

\begin{table}[htbp]
\centering
\renewcommand{\arraystretch}{1.12}
\begin{tabular}{cl@{\hspace{1.4em}}cl@{\hspace{1.4em}}cl@{\hspace{1.4em}}cl}
\hline
$h$ & \multicolumn{1}{c@{\hspace{1.4em}}}{$d_f$} &
$h$ & \multicolumn{1}{c@{\hspace{1.4em}}}{$d_f$} &
$h$ & \multicolumn{1}{c@{\hspace{1.4em}}}{$d_f$} &
$h$ & \multicolumn{1}{c}{$d_f$} \\
\hline
1.54 & 1.8758(9) & 1.60 & 1.8853(3) & 1.80 & 1.9037(2) & 2.50 & 1.938(1)  \\
1.56 & 1.8796(6) & 1.65 & 1.8910(2) & 1.90 & 1.9105(2) & 3.00 & 1.9517(7) \\
1.58 & 1.8826(4) & 1.70 & 1.8958(2) & 2.00 & 1.9165(2) & 3.50 & 1.9613(6) \\
\hline
\end{tabular}
\caption{Spanning-cluster fractal-dimension estimates for DGFF two-sided
level sets with periodic boundary conditions at the indicated occupation
cutoffs, matching Table I of the Letter.}
\label{tab:fractal_dimensions}
\end{table}

\begin{figure}[htbp]
\centering
\includegraphics[width=0.7\linewidth]{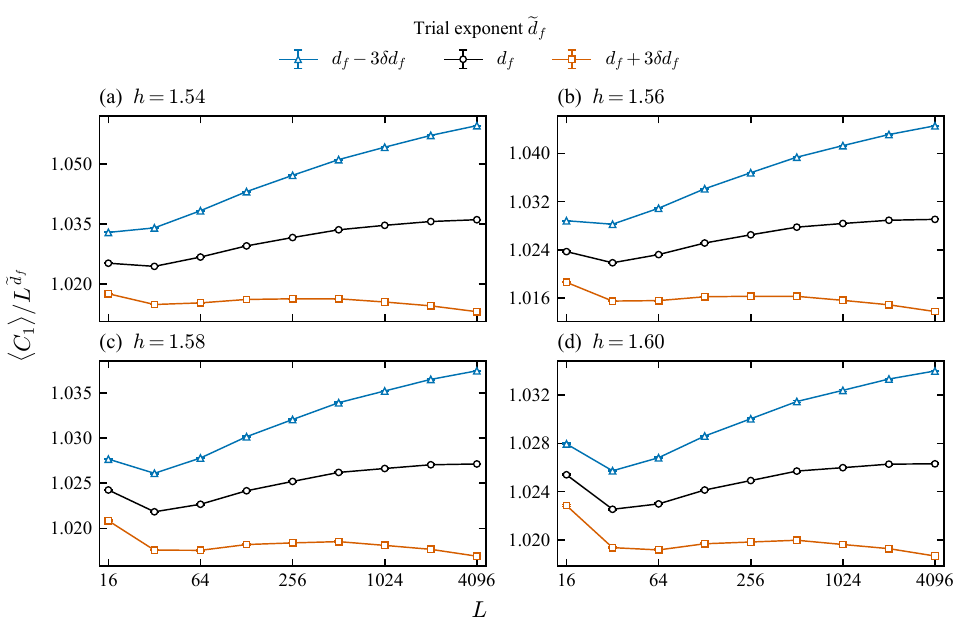}
\caption{Spanning-cluster mass divided by $L^{\widetilde{d}_f}$ for $h=1.54$ to
$1.60$. Black circles use the tabulated $d_f$; blue triangles and
orange squares use $d_f-3\delta d_f$ and $d_f+3\delta d_f$,
respectively. The horizontal axis is logarithmic.}
\label{fig:mass_stability_1}
\end{figure}

\begin{figure}[p]
\centering
\includegraphics[width=\linewidth,height=.41\textheight,keepaspectratio]{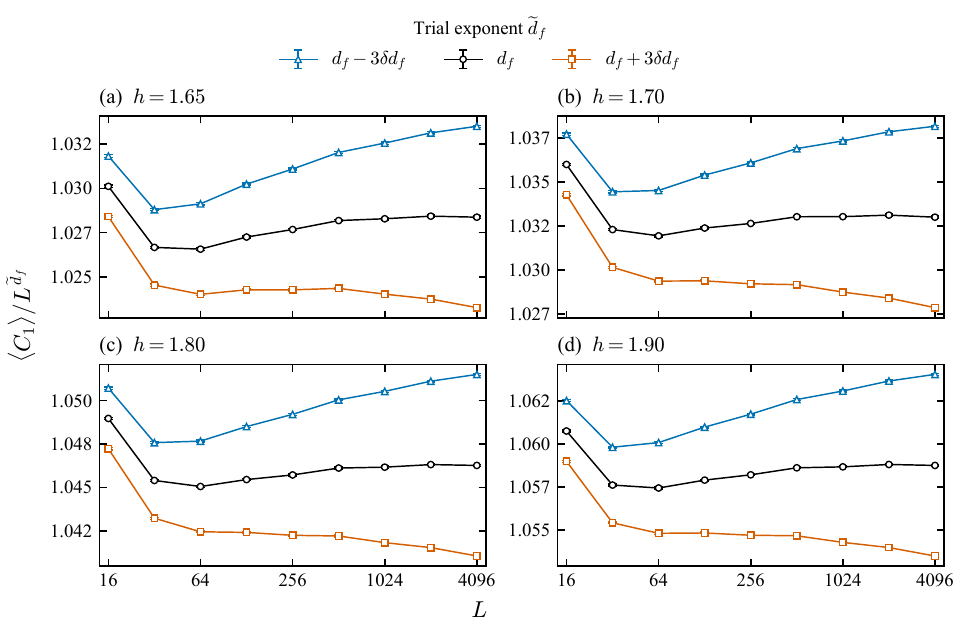}
\caption{Rescaled spanning-cluster mass for $h=1.65$ to $1.90$.
Symbols and error bars are as in Fig.~\ref{fig:mass_stability_1}.}
\label{fig:mass_stability_2}
\par\medskip
\includegraphics[width=\linewidth,height=.41\textheight,keepaspectratio]{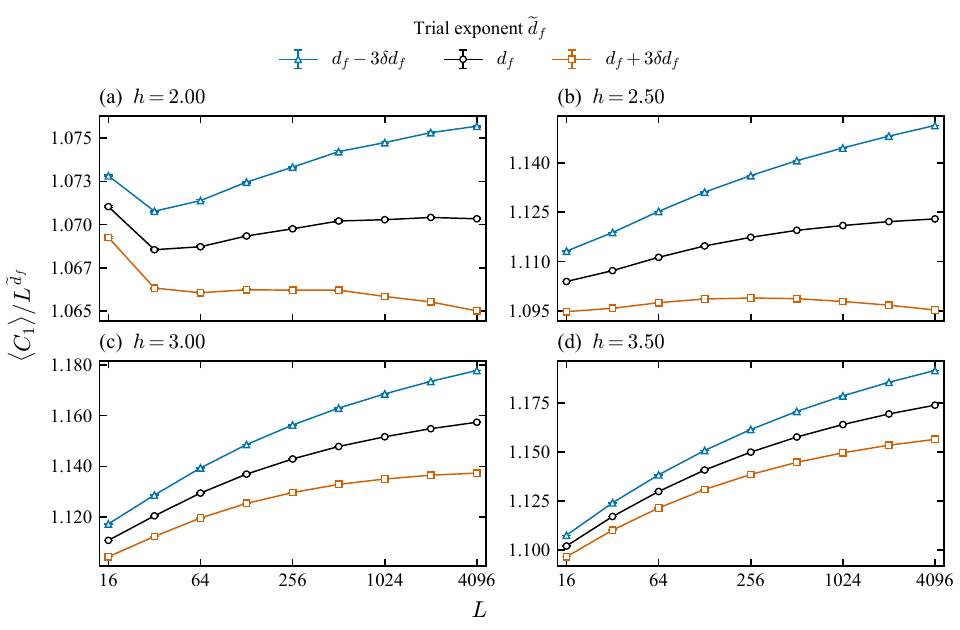}
\caption{Rescaled spanning-cluster mass for $h=2.00$ to $3.50$.
Symbols and error bars are as in Fig.~\ref{fig:mass_stability_1}.}
\label{fig:mass_stability_3}
\end{figure}

Figures~\ref{fig:mass_stability_1}--\ref{fig:mass_stability_3} test
each tabulated exponent by plotting $\langle C_1\rangle/L^{\widetilde{d}_f}$
against $L$. The trial exponent $\widetilde{d}_f$ takes the values
$d_f$ and $d_f\pm3\delta d_f$, where $\delta d_f$ is the quoted uncertainty.

\clearpage
\subsection{Cluster-size distributions}
At fixed height $h$, let $K_B$ denote the number of occupied clusters
with mass in the logarithmic bin $B=[s_{\min},s_{\max}]$, summed over
$N$ realizations of the $L\times L$ torus. The cluster-number density plotted in Fig.~3(b) of
the Letter is
\begin{equation}
  n(s_B)=\frac{K_B}{N L^2\,\Delta s_B},\qquad
  \Delta s_B=s_{\max}-s_{\min}+1,\qquad s_B=\sqrt{s_{\min}s_{\max}}.
\end{equation}
Dividing by $\Delta s_B$ normalizes $n(s)$ per lattice site and per
unit cluster size.

\bibliographystyle{unsrt}
\bibliography{references}